\documentclass[a4paper,11pt]{article}
\usepackage{heppub}

\usepackage{xspace}
\usepackage{placeins}
\usepackage{wasysym}
\usepackage{slashed}
\usepackage{empheq}
\usepackage[font={bf, footnotesize}]{subfig}
\usepackage[usenames,dvipsnames]{xcolor}
\usepackage{xspace}
\usepackage{hyperref}

\newcommand{\nn}{\nonumber}
\newcommand{\autotherm}{\textsc{AutoTherm}\xspace}

\usepackage{marginnote}
\usepackage[normalem]{ulem}
\DeclareUnicodeCharacter{0305}{\=}

\def\Nc{N_{\rm c}}
\def\nf{n_{\rm{f}}}
\def\ns{n_{\rm{s}}}
\def\als{\alpha_{\mathrm{s}}}
\def\alfour{\alpha_{\mathrm{4}}}
\def\Neff{N_{\rm eff}}
\def\md{m_{\rm D}}
\def\mdfour{m_{\rm{D,4}}}
\def\fpq{f_{\rm PQ}}
\def\nbe{n_{\rm B}}
\def\nfd{n_{\rm F}}
\def\dNeff{\Delta N_{\rm eff}}
\def\gammaw{\Gamma_{\mathrm{w}}}

\title{Thermal axion production at strong coupling}
\author[a]{Jondalar Ku\ss}
\author[b]{, Bruno Scheihing-Hitschfeld}
\author[a]{, Eamonn Weitz}

\affiliation[a]{Faculty of Physics, Bielefeld University, Universitätsstraße 25, 33615 Bielefeld, Germany}
\affiliation[b]{Kavli Institute for Theoretical Physics,\\ University of California, Santa Barbara, California 93106, USA}

\emailAdd{j.kuss@physik.uni-bielefeld.de, bscheihi@kitp.ucsb.edu, eweitz@physik.uni-bielefeld.de}

\date{\today}

\abstract{If hot axions were in equilibrium with the primordial plasma, measurements of their frozen-out abundance should allow for a further constraining of the axion model parameters. To this end, for what concerns the QCD axion, it is imperative to accurately model thermal production around and above the QCD crossover, where the application of perturbative methods is questionable. In this study, we initiate a program that uses holography to compute the axion interaction rate in this temperature regime. First performing a computation in $\mathcal{N}=4$ SYM, which we compare to recent pure-glue lattice results, we subsequently discuss a prescription to extrapolate our result to QCD, before computing the axion frozen-out abundance, in what amounts to a first study of the impact of strong-coupling effects on the hot axion contribution to $\dNeff$. Our results suggest a reduction in the contribution to $\dNeff$, compared to what has been found by state-of-the-art perturbative methods.}
\begin{document}

\maketitle

\section{Introduction}

In the early universe, around the time of cosmic microwave background (CMB) decoupling, the only standard model (SM) relativistic degrees of freedom were photons and neutrinos. Accordingly, the energy density stored in radiation during this epoch can be written as\footnote{The factor of $(4/11)^{4/3}$ in Eq.~\eqref{eq:ed} originates from the difference in temperatures between the cosmic photon and neutrino backgrounds~\cite{Baumann:2022mni}.}
\begin{equation}
    e_{\rm R}(T_{\rm CMB})=e_{\gamma}+e_{\nu}+e_{\rm BSM}=\Big[1+\frac{7}{8}(\Neff^{\rm{SM}}+\dNeff)\left(\frac{4}{11}\right)^{\frac{4}{3}}\Big]e_{\gamma}.
    \label{eq:ed}
\end{equation}
Not including photons, the amount of radiation is parametrized by $\Neff=\Neff^{\rm{SM}}+\dNeff$, with $\Neff^{\rm{SM}}$ referring to the effective number of neutrino species within the SM. $\Neff^{\rm{SM}}$ would be equal to $3$ if the neutrinos had decoupled from the primordial bath instantaneously.

$\Neff=2.99\pm 0.17$ has been measured from CMB data~\cite{SPT-3G:2025bzu}, while $\Neff=2.82\pm 0.08$~\cite{Yeh:2026pil} has been extracted from combining big-bang nucleosynthesis (BBN) and CMB data. The first of these measurements is consistent with the calculated $\Neff^{\rm{SM}}=3.044\pm0.001$\footnote{There has recently been a tremendous amount of effort devoted to determining $\Neff^{\rm{SM}}$~\cite{Mangano:2005cc,deSalas:2016ztq,Bennett:2019ewm,Akita:2020szl,Froustey:2020mcq,Bennett:2020zkv,Cielo:2023bqp,Drewes:2024wbw,Binder:2024vmy,Jackson:2024gtr} to a level of precision that is relevant for improved CMB experiments~\cite{CMB-S4:2026mge}.}, though upcoming CMB experiments will be well-positioned to detect possible deviations from this value~\cite{CMB-S4:2026mge}.

In Eq.~\eqref{eq:ed}, we have allowed for the possibility that there existed additional relativistic degrees of freedom in the early universe, \emph{beyond} the SM, whose effect is parameterized as
\begin{equation}
    \dNeff=\frac{8}{7}\left(\frac{11}{4}\right)^{4/3}\frac{e_{\rm BSM}(T_{\rm CMB})}{e_{\gamma}(T_{\rm CMB})}.
    \label{eq:dneff_start}
\end{equation} 
The subject of this work is the contribution to this quantity from \emph{hot axions}, which we henceforth denote by $\phi$. 

The axion is at the forefront of 
high-energy physics research. The QCD axion proposes a solution to the infamous strong CP problem ~\cite{Peccei:1977ur,Weinberg:1977ma,Wilczek:1977pj}. From non-thermal production through the misalignment mechanism~\cite{Preskill:1982cy,Abbott:1982af,Dine:1982ah}, and the decay of topological effects~\cite{Davis:1986xc,Harari:1987ht}, they could also account for the observed amount of dark matter. Axion-like particles (ALPs) could furthermore provide a source of dark energy~\cite{Frieman:1995pm,Nomura:2000yk,Kaloper:2005aj} or inflation~\cite{Freese:1990rb,Adams:1992bn,Kim:2004rp,Visinelli:2011jy,Freese:2017ace}. See~\cite{Pajer:2013fsa,Marsh:2015xka,DiLuzio:2020wdo,Visinelli:2025gzg} for a non-exhaustive selection of reviews. 

Hot axions would instead constitute a source of \emph{dark radiation}. If such a species was in equilibrium with the primordial plasma, its frozen-out abundance could potentially leave a detectable imprint on $\Neff$ through Eq.~\eqref{eq:dneff_start}, and thus allow for a constraining of the parameters inherent to the axion model, such as $\fpq$, to be introduced momentarily.

For the KSVZ axion~\cite{Kim:1979if,Shifman:1979if}, at temperatures far below the Peccei-Quinn scale, $\fpq$, the axion couples directly only to gluons via 
\begin{equation}
    \mathcal{L}_{\rm {SM} +\phi}=\mathcal{L}_{\rm SM}+\frac12 \left(\partial_{\mu}\phi\right)^2
    -\frac{\als}{8\pi\fpq}\phi F_{\mu\nu}^{a}\tilde{F}^{\mu\nu,\,a}+\mathcal{O}\left(\frac{1}{\fpq^2}\right),
    \label{eq:ksvz_eft}
\end{equation}
where $\als=g_{\rm s}^2/4\pi$ is the QCD coupling, and $\tilde{F}^{\mu\nu}=1/2\varepsilon^{\mu\nu\rho\sigma}F_{\rho\sigma}$ is the dual of the gluon field-strength tensor, $F$.

Extracting this frozen-out abundance reduces to solving the Boltzmann equation for the axion phase-space density, $f_\phi$ 
\begin{equation}
    \partial_t f_{\phi}(k)-H\,k\,\partial_{k}\,f_\phi(k)=\Gamma(k)\Big[\nbe(k)-f_\phi(k)\Big]+\mathcal{O}\left(\frac{1}{\fpq^4}\right),
    \label{eq:boltz_start}
\end{equation}
whose form is in part borne from the fact that hot axions can be approximated to have light-like momenta, $K=\left(\omega,\mathbf{k}\right)$, with $k\equiv \omega=|\mathbf{k}|$.

The term on the right-hand side of Eq.~\eqref{eq:boltz_start} contains the interaction rate, $\Gamma(k)$, whose computation comprises much of the focus of this paper. It describes the rate at which axions -- in a thermal bath with evolving temperature -- can adjust their density if they are initially near equilibrium. On the left-hand side, the term with the Hubble rate, $H$, encodes the expansion of the universe according to the Friedmann-Lemaître-Robertson-Walker (FLRW) spacetime. In the end, it is the competition between these two effects that dictates the axion's frozen-out abundance. $\nbe(k)=1/(\exp(k/T)-1)$ is the Bose-Einstein distribution function.

$\Gamma(k)$ can be obtained using the well-known expression 
from thermal field theory~\cite{Weldon:1983jn,Bodeker:2015exa},
\begin{equation}
    \Gamma(k)=\frac{1}{k}\text{Im}\,\Pi^{R}_\phi(K)\Big\vert_{K^2=0} \label{eq:retarded-a-self-energy},
\end{equation}
where $\Pi^{R}_\phi(K)$ is the retarded axion self-energy. This formula is accurate to leading order (LO) in the axion-gluon coupling, and to all orders in all other internal interactions of the hot plasma. In contrast to the usual collision term in the Boltzmann equation (see App.~\ref{app:wk}), Eq.~\eqref{eq:retarded-a-self-energy} allows for the straightforward computation of $\Gamma(k)$ when the plasma is strongly coupled, as long as the axion is weakly coupled to the plasma.

For $k\gtrsim T$, modern perturbative calculations of $\Gamma(k)$ require the use of hard thermal loop (HTL) resummation~\cite{Braaten:1989mz,Braaten:1991gm} to account for the emergence of collective effects~\cite{Braaten:1991dd,Masso:2002np,Graf:2010tv,Salvio:2013iaa,Bouzoud:2024bom}. Recently, the calculation of $\Gamma(k)$ has been extended to the entire momentum range, with the help of classical lattice simulations to treat the regime where the main contribution to the rate comes from the ultrasoft scale.\footnote{We describe this calculation in more detail when comparing to it in Sec.~\ref{sec:results}.} This represents an important achievement, since the rate from the LO computation for $k\gtrsim T$ notoriously suffers from negativity issues. Still, for production around energies of $1-100\,\text{GeV}$, $g_{\rm s}$ is $\mathcal{O}(1)$, putting into question the convergence properties of the perturbative expansion.

The above issue serves as ample motivation to try and understand the impact of strong-coupling effects on $\Gamma(k)$. Such a study necessarily precludes carrying out an expansion in powers of the coupling, and therefore requires the use of techniques that circumvent traditional perturbation theory. The AdS/CFT correspondence~\cite{Maldacena:1997re,Witten:1998qj} provides an analytically tractable framework in which a class of quantum field theories can be studied in their strong coupling limit through a duality with a gravitational description in a higher-dimensional spacetime that maps the strong-coupling limit in the field theory to the (semi)classical limit in the gravitational description. Concretely, $\mathcal{N}=4$ SYM in the limit $N_c \to \infty$ is dual to type IIB string theory in a 10-dimensional ${\rm AdS}_5 \times S_5$ background. The strong-coupling limit $\lambda = N_c g^2 \to \infty$ suppresses quantum fluctuations of strings in the gravitational description, leaving only classical gravity equations of motion to be solved. In this way, one may access the limit $\lambda \to \infty$ of the gauge theory without the need to use perturbation theory (more precisely, by performing a perturbative expansion in $1/\sqrt{\lambda}$ rather than in $\lambda$). 

The price to pay for the use of AdS/CFT techniques is that the gauge theories that are directly accessible in this way do not include QCD. That being said, a lot of insight has been gained about strongly coupled gauge theories via holographic calculations. Famously, the shear viscosity per entropy density of strongly coupled $\mathcal{N}=4$ SYM is given by $\eta/s = 1/(4\pi)$ as a result of an AdS/CFT calculation~\cite{Policastro:2001yc}, which remains to this day astonishingly close to the results from its determination via Bayesian analysis of heavy-ion collision data~\cite{Nijs:2020roc,Nijs:2023yab,JETSCAPE:2020mzn,Gotz:2025wnv}.
Furthermore, comparing weakly and strongly coupled $\mathcal{N}=4$ SYM --- i.e., the same theory in different limits --- and in parallel comparing weakly coupled QCD with weakly coupled $\mathcal{N}=4$ SYM using perturbation theory, separately or together, has proven extremely rewarding. An example of the former is the thermodynamics of $\mathcal{N}=4$ SYM as a function of the coupling~\cite{Du:2020odw,Du:2021jai}. An example where all of the above comparisons have been carried out is the program to determine the heavy quark diffusion coefficient~\cite{Moore:2004tg,Casalderrey-Solana:2006fio}, culminating in a rather remarkable agreement of its lattice QCD determination~\cite{HotQCD:2025fbd} (which followed after a decades-long effort~\cite{Petreczky:2005nh,Caron-Huot:2009ncn,Banerjee:2011ra,Brambilla:2020siz,Altenkort:2020fgs,Brambilla:2022xbd,Altenkort:2023oms,Altenkort:2023eav}) with perturbative QCD at high temperatures~\cite{Caron-Huot:2007rwy,Caron-Huot:2008dyw,Burnier:2010rp,Eller:2019spw,Scheihing-Hitschfeld:2022xqx,Scheihing-Hitschfeld:2023tuz,delaCruz:2024cix} and with the strongly coupled $\mathcal{N}=4$ SYM result~\cite{Casalderrey-Solana:2006fio} at temperatures just above the QCD crossover. We look forward to an analogous program devoted to the determination of $\Gamma(k)$ in the coming years.

The layout of the paper goes as follows. Sec.~\ref{sec:sc} contains our main result, where we compute the axion interaction rate from a strongly coupled $\mathcal{N}=4$ SYM plasma using AdS/CFT. We follow by comparing to the LO result, as well as two recent pure-glue lattice investigations of closely related objects~\cite{Neubauer:2026avh,Bonanno:2026ocw}. In Sec.~\ref{sec:extrap}, we motivate and provide a prescription for extrapolating our strongly coupled result to QCD, using the conjecture from~\cite{Liu:2006he}. In Sec.~\ref{sec:results}, we demonstrate the impact of our strongly coupled rate on the observable $\dNeff$, and in Sec.~\ref{sec:conc} we conclude. The calculation of the LO $\mathcal{N}=4$ rate is outlined in App.~\ref{app:wk}.

\section{Strongly coupled rate}\label{sec:sc}

The holographic duality~\cite{Maldacena:1997re,Witten:1998qj} provides one of the few tools currently available to carry out calculations of real-time observables in strongly coupled gauge theories. Crucially for our purposes, it also allows one to do calculations at nonzero temperature. In what follows, we first review some general statements, to then focus on the calculation of $2$-point functions, as required to obtain the retarded axion self-energy, Eq.~\eqref{eq:retarded-a-self-energy}. Our calculation follows the prescription of~\cite{Son:2002sd}.

\subsection{$\mathcal{N}=4$ thermal axion production from AdS/CFT}
In its briefest form, the holographic duality is the statement of the equality (in Euclidean signature) 
\begin{equation}
    \left\langle e^{\int_{\partial M } \tilde{\phi} \mathcal{O} } \right\rangle = e^{- S_{\rm cl}[\Phi] } \, , \label{eq:duality}
\end{equation}
where the left-hand side is an expectation value in a quantum field theory defined on the manifold $\partial M$, which is the boundary of a higher-dimensional manifold $M$ on which $S_{\rm cl}[\Phi]$ is defined. We will focus on the situation where the fields $\tilde{\phi},\Phi$ that we keep track of are scalars (with all other fields that define the theory being implicit in this expression). In this case, $\tilde{\phi}$ is the value of the bulk scalar field $\Phi$ on the boundary $\partial M$.

For our purposes, because the axion coupling to the gauge field in QFT appears exactly in the form $\phi \, \mathcal{O}$, the axion self-energy is given by the 2-point correlator of   
\begin{equation}
    \mathcal{O}(x) = \frac14 F^{a}_{\mu \nu} \tilde{F}^{{{a}},\,\mu \nu} \, . 
\end{equation}
This means that, provided we have an analog scalar field $\tilde{\phi}$ in the holographic duality such that it couples to $\mathcal{O}$ in the same way, i.e., in the form $\tilde{\phi} \, \mathcal{O}$, then correlation functions of $\mathcal{O}$ and thus the axion self-energy can be calculated by taking functional derivatives with respect to $\tilde{\phi}$ on both sides of Eq.~\eqref{eq:duality}. Explicitly,
\begin{equation}
    \left\langle \mathcal{O}(x_1) \mathcal{O}(x_2)  \right\rangle = \left. \frac{\delta}{\delta \tilde{\phi}(x_1)} \frac{\delta}{\delta \tilde{\phi}(x_2)} \left\langle e^{\int_{\partial M } \tilde{\phi}\,\mathcal{O} } \right\rangle \right|_{\tilde{\phi} = 0} = \left. \frac{\delta}{\delta \tilde{\phi}(x_1)} \frac{\delta}{\delta \tilde{\phi}(x_2)} e^{- S_{\rm cl}[\Phi] }  \right|_{\tilde{\phi} = 0} \, .
\end{equation}

Following the holographic dictionary, this axion $\tilde{\phi}$ is dual to a minimally coupled massless scalar, with 5D action given by
\begin{equation}
    S_{\rm cl}[\Phi] = \kappa \int d^5 x \sqrt{-g} g^{\mu \nu} \partial_\mu \Phi\partial_\nu \Phi\, , \label{eq:scalar-5D-action}
\end{equation}
where the metric $g_{\mu \nu}$ encodes the state of the dual gauge theory. $\kappa = - \frac{N_c^2}{16\pi^2 R^3}$ is a normalization constant. For $\mathcal{N}=4$ SYM theory at temperature $T$, one has (in Poincar\'e coordinates)
\begin{equation}
    ds^2 = g_{\mu \nu} dx^\mu dx^\nu = \frac{R^2}{z^2} \left[ f(z) d\tau^2 + d{\bf x}^2 + \frac{dz^2}{f(z)} \right] \, , \label{eq:metric}
\end{equation}
where we have omitted the $S_5$ part of the AdS${}_5 \times S_5$ metric as it will not play a role in our discussion, and we have maintained the Euclidean signature for consistency with the previous expressions. The temperature enters the metric through the so-called blackening factor $f(z)$
\begin{equation}
    f(z) = 1 - (\pi T z)^4 \, ,
\end{equation}
which defines a spacetime horizon at $z = (\pi T)^{-1}$.

So far, this discussion relies on the signature being Euclidean. In principle, if one had analytic access to the results of calculations of $2$-point functions in this signature, this would be sufficient for all practical purposes, as all of the real time $2$-point functions (time-ordered, Wightman, retarded, etc.) would be determined via analytic continuation. In practice, one typically only has access to numerical solutions, and so the analytic continuation is not so straightforward. It is then practical to consider the calculation of these functions directly in real time. The additional complications that emerge in doing so are not specific to theories with a holographic dual: they are a direct consequence of the fact that the path integral representation adequate for the calculation of thermal correlation functions requires introducing (at least) $2$ copies of the field degrees of freedom as integration variables. Correspondingly, the same is true in the gravitational description: each segment of the complex closed-time-path in the field theory formulation is the boundary of a manifold that extends into the bulk and satisfies appropriate matching conditions at the ``corners'' of the complex time path and into the bulk from these points. The systematic derivation of this is discussed in~\cite{Skenderis:2008dh,Skenderis:2008dg,vanRees:2009rw}.

That being said, the realization that real-time thermal correlators could be calculated using holography dates back to~\cite{Son:2002sd,Herzog:2002pc}. At that point, the way to determine thermal $2$-point functions relied on a well-motivated prescription imposing ``ingoing'' boundary conditions for the mode solutions at the horizon of the gravity description and identifying the result with the corresponding retarded $2$-point function (see~\cite{vanRees:2009rw} for a derivation of this prescription from the matching conditions discussed in the previous paragraph). Because of its practical simplicity, we will use the original prescription of~\cite{Son:2002sd} to carry out our calculation. We note that a more refined prescription (consistent with~\cite{Skenderis:2008dh,Skenderis:2008dg,vanRees:2009rw}) applicable to non-equilibrium settings has been proposed since then~\cite{Glorioso:2018mmw}.

The retarded $2$-point function we are after
\begin{equation}
    G^R(\omega,{\bf k}) = i \int dt \, d^3{\bf x} \, e^{i\omega t - i {\bf k} \cdot {\bf x}} \theta(t) \langle [ \mathcal{O}(x), \mathcal{O}(0) ] \rangle \, ,    
    \label{eq:ret_cor}
\end{equation}
and the axion self-energy
\begin{equation}
    \Pi^{R}_{\phi}(K)=\left(\frac{\alpha_4}{2\pi\fpq}\right)^2\,G^{R}(K) \, ,
\end{equation}
then follow from solving the equations of motion implied by Eq.~\eqref{eq:scalar-5D-action}, imposing the appropriate (ingoing) boundary conditions in real time at the horizon, and evaluating the action on the solution as a function of its value at the boundary. 
All of the above steps were taken care of by~\cite{Son:2002sd}. Concretely, in order to calculate the retarded correlator of the operator $\mathcal{O}$ dual to the scalar $\Phi$ we need to solve the mode equation for linearized $\Phi$ perturbations, namely
\begin{equation}
    f_{k}'' - \frac{1+u^2}{u(1-u^2)} f_{k}' + \frac{1}{u(1-u^2)} \left[ \frac{\omega^2}{(2\pi T)^2}  \frac{1}{1-u^2} - \frac{k^2}{(2\pi T)^2} \right] f_{k} = 0 \, , \label{eq:modeEq}
\end{equation}
where $u = (\pi T z)^2$, with which the retarded correlator of $\mathcal{O}$ is given by
\begin{equation}
    G^R(\omega,k) = - 2 K \lim_{z \to 0} \sqrt{-g} g^{zz} f_{k}^*(z) \partial_z f_k(z) \, , \label{eq:retarded-corr}
\end{equation}
where $f_k$ is the solution to the mode equation with ingoing boundary conditions at the horizon $u = 1$, and normalized such that $f_k(z=0)=1$.

To select the ingoing boundary condition at $u = 1$, we write
\begin{equation}
    f_k(u) = (1 - u^2)^{-i\omega/2} F_k(u) \, ,
\end{equation}
and demand that $F_k$ be regular at $u = 1$. This automatically scales out the oscillatory component of the solution as $u\to 1$, as one can see from the fact that the resulting equation
\begin{equation}
    F_k'' - \left( \frac{1 + u^2}{u(1-u^2)} - \frac{2 i \omega u}{1-u^2} \right) F_k' + \left( \frac{\omega^2 (1/u - u^2) }{(1-u^2)^2} - \frac{k^2}{u(1-u^2)} \right) F_k = 0 \, ,  \label{eq:modeEq-Reg}
\end{equation}
admits a regular solution at $u=1$ provided that
\begin{equation}
    -(2 - 2i\omega) F_k'(1) + \left( \frac32 \omega^2 - k^2 \right) F_k(1) = 0 \qquad \iff \qquad
    \frac{F_k'(1)}{F_k(1)} = \frac{3\omega^2 - 2k^2 }{4 (1-i\omega)} \, . \label{eq:hor-cond}
\end{equation}
This condition now fully defines a boundary value problem for $F_k$, with boundary conditions specified by $F_k(0) = 1$ and Eq.~\eqref{eq:hor-cond}. We will later specialize to $k = \omega$; it is straightforward to extend our calculation to other configurations. 

It is worth noting that for any momentum configuration $k = \beta \omega$ characterized by a fixed $\beta$, the small frequency expansion of $F_k$ (i.e., the limit $\omega \to 0$) is independent of $\beta$ up to linear order in $\omega$ inclusive. This is easy to see by solving Eq.~\eqref{eq:modeEq-Reg} order by order in $\omega$, writing out
\begin{equation}
    F_k(u) = F_k^{(0)}(u) + \omega F_k^{(1)}(u) + \omega^2 F_k^{(2)}(u) + \ldots \, ,
\end{equation}
with $F_k^{(0)}(u) = 1$. Imposing the boundary condition $F_k^{(m>1)}(u=0) = 0$ and~\eqref{eq:hor-cond} order-by-order in $\omega$, all of the functions $F_k^{(m>1)}(u)$ are systematically calculable. In particular, $F_k^{(1)}(u)$ obeys an equation that is independent of $\beta$, equivalent to the one that~\cite{Son:2002sd} used to calculate the Chern-Simons diffusion rate (which is defined from the zero-frequency limit of the same correlator we study here, but taking $k = 0$ from the start). This serves as a cross-check of our result.\footnote{It should be noted that this equation, and many others that appear in holography have received a lot of attention from the point of view of the description of the quasinormal modes of this strongly coupled setup and of thermalization phenomena~\cite{Horowitz:1999jd,Kovtun:2005ev,Kovtun:2006pf,Heller:2013oxa,Grozdanov:2016vgg}.}

We note that the same equation~\eqref{eq:modeEq} with $k = \omega$ appears in the calculation of the thermal emission rate of gravitational waves at strong coupling~\cite{Castells-Tiestos:2022qgu}, ultimately due to the fact that the equation of motion for the metric perturbation $h_y^x$ is the same as for the scalar $\Phi$. Furthermore, because the kinematic regime of interest for gravitational wave production is also the same as for the axion interaction rate, namely, light-like momenta $\omega = k$, we will be able to directly cross-check our calculation with that of~\cite{Castells-Tiestos:2022qgu}. While our results will obviously be different in how we apply them to phenomenology, we will also show results for the retarded correlator in a broader range of momentum than~\cite{Castells-Tiestos:2022qgu}, and numerically extract the asymptotic behavior of the corresponding spectral function at large (light-like) momentum. The main practical difference is the method of solution we employ.

To solve Eq.~\eqref{eq:modeEq-Reg}, we employ the pseudospectral method~\cite{boyd01}. The pseudospectral method is an efficient way to numerically solve boundary value problems such as Eq.~\eqref{eq:modeEq-Reg}. Specifically, we introduce a decomposition of $f_k$ in terms of a basis of Chebyshev polynomials,
\begin{equation}
    F_k(u) = \sum_{i=0}^{N_{\rm coll} - 1} c_i T_i(2u-1) \, , \label{eq:sol-ansatz}
\end{equation}
with $c_i$ unknown coefficients that we need to determine and $T_i$ the Chebyshev polynomial of order $i$. The number of terms in the sum, $N_{\rm coll}$, is the number of polynomials we will include in the basis, and it is also the number of \textit{collocation points} that we will use. The collocation points $\{u_i\}_{i=1}^{N_{\rm coll}}$ are the set of values of $u$ at which we shall evaluate the right-hand side of Eq.~\eqref{eq:sol-ansatz} to cast the differential equation~\eqref{eq:modeEq-Reg} as a linear problem of the form $M_{ij} c_j = a_i$. We emphasize that $a_i$ is nonzero only because, in addition to the equation of motion~\eqref{eq:modeEq-Reg}, it also encodes the boundary conditions at $u = 0$ and $u=1$, which make the system nontrivial. That is to say, two of the collocation points lie at the boundaries of the $[0,1]$ interval, and therefore two linear combinations of the $c_i$'s automatically take care of the boundary conditions. This can be nontrivial for other methods (such as shooting methods) to solve boundary value problems.

That being said, not all choices of collocation points as $N_{\rm coll} \to \infty$ guarantee that the solution  obtained converges to the exact solution of the differential equation~\eqref{eq:modeEq-Reg}. At the same time, it turns out there exists an optimal choice to do this. In particular, if we choose our collocation points to be exactly at the zeroes of $T_{N_{\rm coll}}(2u-1)$, the solution is guaranteed to converge to the solution of Eq.~\eqref{eq:modeEq-Reg} where the error goes like $\exp(- c N_{\rm coll})$, with $c$ a positive constant~\cite{boyd01}. This means that with this choice of collocation points, the convergence with $N_{\rm coll}$ is quite fast. We can also vary the number of collocation points to get an estimate of the error.

\begin{figure}
    \centering
    \includegraphics[width=0.95\linewidth]{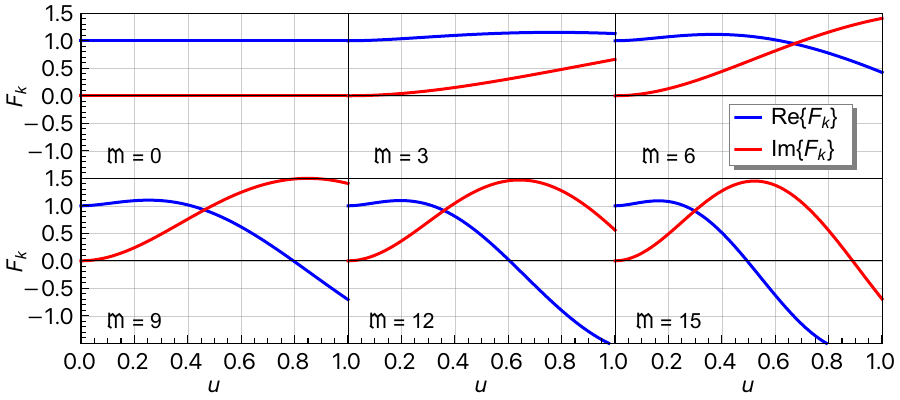}
    \caption{Mode solutions obtained by solving Eq.~\eqref{eq:modeEq-Reg}, labeled by $\mathfrak{w} = k/(2\pi T)$.}
    \label{fig:mode-sols}
\end{figure}

We show selected solutions to Eq.~\eqref{eq:modeEq-Reg} with $k = \omega$ in Figure~\ref{fig:mode-sols}. These were obtained with $N_{\rm coll} = 33$. We have checked that the same calculation with $N_{\rm coll} = 65$ does not yield any appreciable difference.

As discussed above, the correlator we are interested in is determined by Eq.~\eqref{eq:retarded-corr}, which is in turn directly determined in terms of derivatives of $F_k$, the function we solved for. It is, however, slightly less straightforward than the formula suggests, because $g^{zz} = u (1-u^2)/R^2$, $\sqrt{-g} = R^5 u^{-5/2} $, $\partial_z = 2 u^{1/2} \partial_u$ which means that writing out the expression for the retarded correlator we obtain
\begin{equation}
    G^R(\omega,k) = -4 \kappa R^3 \lim_{u \to 0} \frac{1-u^2}{u} f_{k}^*(u) \partial_u f_k(u) \, , \label{eq:retarded-corr-2}
\end{equation}
which is singular because of the overall $u^{-1}$ as $u \to 0$. This divergence encodes the fact that the boundary term in the action of the scalar, in addition to the retarded contribution we are after, also contains a contact term that can be traced to the divergence that is generated in a correlation function when the two fields are at the same position, and is proportional to derivatives of the Dirac delta function. If one follows the discussion of the boundary conditions carefully and their identification with different branches of the Schwinger-Keldysh contour presented in~\cite{vanRees:2009rw}, these terms drop out. See also~\cite{Nijs:2023dks} for a similar discussion in the context of the calculation of a time-ordered correlation function.

To show how these terms appear, let us keep $k$ and $\omega$ as independent variables. Explicitly, examining the mode equation~\eqref{eq:modeEq} it is straightforward to check that any solution $f_k$ that is regular as $u \to 0$ will satisfy
\begin{equation}
    f_k'(0) - \frac{\omega^2 - k^2}{(2\pi T)^2} f_k(0) = 0 \, ,
\end{equation}
implying that the limit in Eq.~\eqref{eq:retarded-corr-2} diverges as
\begin{equation}
    \lim_{u \to 0} \frac{\omega^2 - k^2}{u} \, .
\end{equation}
However, this is precisely the contact term we anticipated (to be precise, it is a contribution proportional to $\Box \delta(x-x')$ to the correlator), coming from acting with functional derivatives on Eq.~\eqref{eq:duality} at the same point in spacetime.

\begin{figure}
    \centering
    \includegraphics[width=0.75\linewidth]{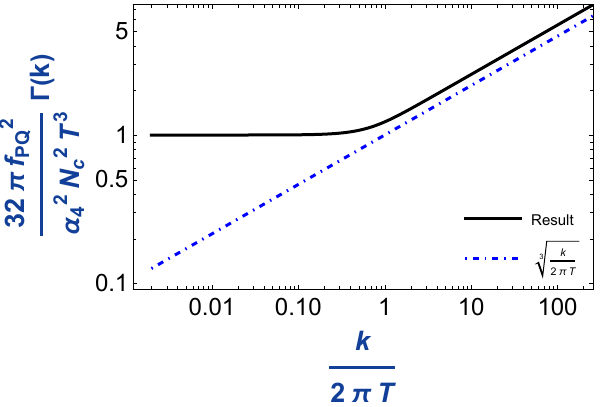}
    \caption{Axion interaction rate as calculated via the two-point function of $F\tilde{F}$.}
    \label{fig:rate-result}
\end{figure}

To isolate the regular part of Eq.~\eqref{eq:retarded-corr-2}, one simply subtracts the divergent piece and then takes the limit. This allows one to use L'Hopital's rule in Eq.~\eqref{eq:retarded-corr-2} to obtain
\begin{align}
    G^R(\omega,k) &= -4 \kappa R^3 \lim_{u \to 0} \partial_u \left[ f_{k}^*(u) \partial_u f_k(u) \right] \nonumber \\
    &= - 4 \kappa R^3 \left[ |f_k'(0)|^2 + f_{k}^*(0) f''_{k}(0) \right]  \, . \label{eq:retarded-corr-3}
\end{align}
Furthermore, the normalization of $f_k$ is set such that $f_k(0) = 1$, and as such
\begin{equation}
    G^R(\omega,k) = -4 \kappa R^3 \left[ \frac{(\omega^2 - k^2)^2}{(2\pi T)^4} + f''_k(0) \right] \, . \label{eq:retarded-corr-4}
\end{equation}
As such, in terms of $F_k$, and setting $k = \omega$, we have
\begin{equation}
    G^R(k,k) = - 4 \kappa R^3 \left[\frac{i k}{2\pi T} + F''_k(0) \right] \, ,
\end{equation}
recalling that $\kappa = - \frac{N_c^2}{16\pi^2 R^3}$. Assembling everything together, we have 
\begin{align}
    \Gamma(k) &= 
    \left(\frac{\alpha_4}{2\pi f_{\rm PQ} }\right)^2 \frac{{\rm Im} \,  G^R(k,k) }{k} \nn \\
    &= 
    \left(\frac{\alpha_4}{2\pi f_{\rm PQ} }\right)^2 \frac{\pi^2 N_c^2 T^4}{4} \left( \frac{1}{2\pi T} + \frac{{\rm Im} \, F_k''(0)}{k} \right)   \nn \\
    &= \frac{ \alpha_4^2 N_c^2 T^3 }{ 32  \pi f_{\rm PQ}^2 } \left( 1 + \frac{{\rm Im} \, F_k''(0)}{ k/(2\pi T) } \right) \, ,
    \label{eq:int_to_self}
\end{align}
where $\alpha_4=g_4^2/4\pi$ is related to the gauge coupling in $\mathcal{N}=4$ SYM. This is our main result. We plot this quantity in Fig.~\ref{fig:rate-result}. At small $k$, we recover the Chern-Simons diffusion rate from~\cite{Son:2002sd},
\begin{equation}
    \Gamma_{\rm {CS}}=\left(\frac{\alpha_4}{8\pi}\right)^2\int d^4x\langle F^{a}_{\mu\nu}(x)\tilde{F}^{a\,\mu\nu}(0)\rangle=2T\fpq^2\,\Gamma(0)=\frac{\left(\alpha_4\Nc\right)^2}{16\pi}T^4 \, .
\end{equation}
At large $k$, the result seems to be approximately described by $a \left(\tfrac{k}{2\pi T} \right)^{1/3}$, with the constant prefactor being $a \approx 1.187945$. The transition between these two regimes (from being determined by $\Gamma_{\rm CS}$ to a power law at large $k$) happens at $k \sim 2\pi T$.

\begin{figure}
    \centering
    \includegraphics[width=0.6\linewidth]{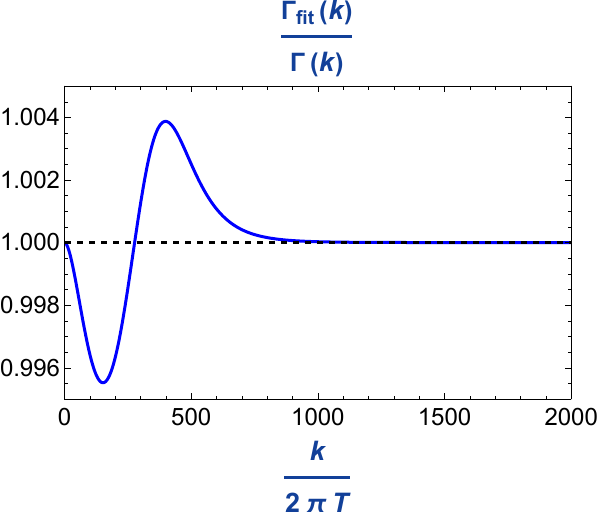}
    \caption{Ratio between fit and numerically calculated rate.}
    \label{fig:ratio-fit-rate}
\end{figure}

It is possible to do a fit of the form
\begin{align}
    \Gamma_{\rm fit}(k) = \frac{\alpha_4^2 N_c^2 T^3 }{32 \pi f_{\rm PQ}^2 } \left( 1 + \left(  \frac{a^3 k}{2\pi T} \right)^{2\beta} \right)^{\frac{1}{6\beta}} \, , & & a = 1.187945 \, ,
    \label{eq:str_fit_fin}
\end{align}
with $\beta$ an adjustable parameter. We find that $\beta = 6/5$ yields a fit that is within 0.5\% of the exact result for all values of $k$. See Fig.~\ref{fig:ratio-fit-rate} for a comparison between the numerically calculated rate and this fit expression.

We remark that the strong-coupling result, Eq.~\eqref{eq:str_fit_fin}, is power-law enhanced in $k/T$ at large $k$. This is in contrast to the LO, $k\gtrsim T$ weak-coupling $\mathcal{N}=4$ result, computed in App.~\ref{app:wk}, which, similarly to its QCD counterpart, is rather logarithmically enhanced in $k/T$. 

\begin{figure}
    \centering
        \includegraphics[width=\linewidth]{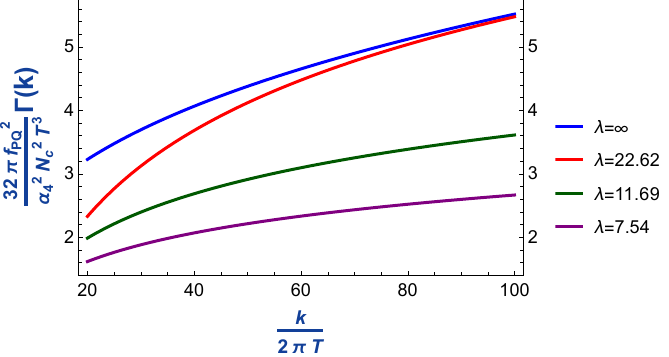}%
        \caption{Comparison between strongly and weakly coupled equilibration rates. We compare the weakly and strongly coupled rates for different values of the t'Hooft coupling, $\lambda$.}
        \label{fig:neq4_wk_vs_strg}
\end{figure}

A comparison of the $\mathcal{N}=4$ rates is shown in Fig.~\ref{fig:neq4_wk_vs_strg}, where the $\Nc\to\infty$ limit has been taken for the weak-coupling rate\footnote{That is, we make the replacement $\Nc^2 -1\to \Nc^2$ in Eq.~\eqref{eq:wk_asym} for the sake of the comparison between the rates, while keeping $\Nc=3$.}, and we have furthermore shown its asymptotic form, given by Eq.~\eqref{eq:wk_asym}. We can see that the holographic rate is generically much larger, with agreement with the strong-coupling rate at $\lambda\approx 20$. For the case of gravitational wave production, considered in~\cite{Castells-Tiestos:2022qgu}, the situation is markedly different. There, the weak-coupling result is much larger for the couplings we have looked at above; the holographic rate is similar for $\lambda\approx 0.5$.

For the transverse broadening coefficient, $\hat{q}$, which characterizes the diffusion (in transverse momentum) of a fast particle propagating through a plasma, the situation is more similar to the case at hand~\cite{Liu:2006he,Casalderrey-Solana:2006fio,Ghiglieri:2018ltw,Bouzoud:2024bom}.\footnote{We are thankful to Jacopo Ghiglieri for pointing this out to us, following a preliminary presentation of this work at Strong and Electroweak Matter 2026. This comment led us to realize a mistake in our holographic calculation, which had put it far below the corresponding weak-coupling result for the couplings considered in Fig.~\ref{fig:neq4_wk_vs_strg}.} This is not too surprising, since both quantities are given by correlators involving the field-strength tensor, $F_{\mu\nu}$. It is however not completely clear why the agreement for gravitational wave production occurs for such a small value of $\lambda$. It could be relevant that gravitons couple directly to all fields in the theory, whereas for $\Gamma(k)$ and $\hat{q}$, only gauge boson exchange is relevant at LO.

All of this discussion pertains to a comparison with leading order perturbative results. As we touch on in more detail in the next section, the kinds of rates that we are discussing here are susceptible to large $\mathcal{O}(g)$ corrections~\cite{CaronHuot:2008ni,Ghiglieri:2018ltw}, and this has been seen explicitly for the QCD axion interaction rate~\cite{Bouzoud:2024bom}. We therefore expect that upon the inclusion of $\mathcal{O}(g_4)$ corrections to Eq.~\eqref{eq:neq4_weak_rate}, the agreement between the holographic and perturbative rates would coincide at significantly smaller $\lambda$ than is demonstrated in Fig.~\ref{fig:neq4_wk_vs_strg}.

\subsection{Comparison with 4D lattice results}\label{subsec:latt}
In principle, lattice field theory should be the tool of choice to learn about QCD in the strong-coupling regime. The set of technical challenges one has to deal with on the lattice is however quite different to those encountered in perturbative calculations. For one, lattice calculations are naturally performed in Euclidean time, and analytical continuation back to the Minkowksian domain can induce large uncertainties, particularly for non-local operators such as $\Gamma(k)$.\footnote{Extracting $\text{Im}\,G^{R}(k,k)$ directly from its associated Euclidean correlator counts as an \emph{inverse problem}, the kind of which has historically hampered the study of real-time phenomena on the lattice. See~\cite{Rothkopf:2022fyo} for a recent review on developments in tackling the inverse problem on the lattice.} Fortunately, there has recently been much progress on this front, and we take the opportunity below to compare our holographic rate to two separate lattice investigations relevant for thermal axion production.\footnote{We have not compared to~\cite{Guin:2026kbp}, which looks at thermal axion production at much higher temperatures, where a holographic treatment is not appropriate.} While not a part of our comparisons, we note that the same correlator has been studied at strong coupling and compared to lattice data at spatial separation between the operator $\mathcal{O}$ insertions~\cite{Iqbal:2009xz}. The semi-quantitative success of that comparison between the AdS/CFT result and lattice data at temperatures slightly above the crossover gives us further motivation to present our comparisons in what follows.

\subsubsection*{Weighted integrals of the topological charge spectral function}
In Ref.~\cite{Neubauer:2026avh}, the authors relate a Euclidean correlation function, evaluated at finite Euclidean frequency and imaginary spatial frequency, to weighted integrals over the topological charge spectral function on the light-cone.\footnote{This approach was previously demonstrated in ~\cite{Meyer:2018xpt,Ce:2023oak}, where it was utilized to study thermal photon production on the lattice.} Though direct access to the interaction rate is restricted, such an approach does not rely on any analytic continuation. Making contact with our notation from Eq.~\eqref{eq:ret_cor}, they have access to the Euclidean correlators\footnote{In particular, see Eq. $2.10$ from~\cite{Neubauer:2026avh}. We have written things in terms of the imaginary part of the retarded correlator, which is related to the topological charge spectral function via $\rho(K)=2\,\text{Im}\,G^{R}(K)$.} 
\begin{equation}
    H_{\rm E}(k_n)=\left(\frac{\als}{2\pi}\right)^2\int_{0}^{\infty} \frac{dk'}{2\pi}k'
    \frac{\text{Im}G^{R}(k',k')}{{k'}^2+k_n^2},
\end{equation}
where $k_n=2\pi n T$ is the $n^{\text{th}}$ bosonic Matsubara mode. For each $k_n$, these are divergent for large $k'$, though this issue can be tamed by adding contributions from different Matsubara modes. In~\cite{Neubauer:2026avh}, the linear combinations computed are
\begin{align}
    H_{\rm E}^{(0,1)}&=\left(\frac{\als}{2\pi}\right)^2\int_{0}^{\infty}\frac{dk'}{\pi}\frac{\text{Im}G^{R}(k',k')}{2k'}\frac{(2\pi T)^2}{k'^{2}+(2\pi T)^2}=0.0357(58)T^4,
    \\H_{\rm E}^{(0,1,2)}&=\left(\frac{\als}{2\pi}\right)^2\int_{0}^{\infty}\frac{dk'}{\pi}\frac{\text{Im}G^{R}(k',k')}{2k'}
    \frac{(2\pi T)^2(4\pi T)^2}{(k'^{2}+(2\pi T)^2)(k'^{2}+(4\pi T)^2)}=0.0152(91)T^4,
\end{align}
which are calculated for a single lattice spacing (with $a\,T=1/16$) in a pure-glue gauge theory at one temperature, $T=1.5\,T_c$. With our holographic rate, we find 
\begin{align}
    H_{\rm E,\,hol}^{(0,1)}&= \alpha_4^2\,0.2095\,T^4=\begin{cases}
			0.0189\,T^4, & \alpha_4=0.3\\
            0.0335\,T^4, & \alpha_4=0.4
		 \end{cases},
    \\H_{\rm E,\,hol}^{(0,1,2)}&=\alpha_4^2\,0.1111\,T^4=\begin{cases}
			0.0100\,T^4, & \alpha_4=0.3\\
            0.0178\,T^4, & \alpha_4=0.4
		 \end{cases}.
\end{align}

\subsubsection*{Topological rate at finite momentum}
\begin{figure}
    \centering
        \includegraphics[width=\linewidth]{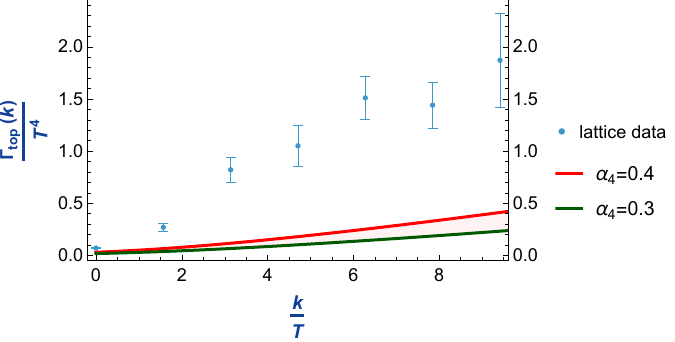}%
        \caption{Comparison of lattice data from~\cite{Bonanno:2026ocw} with our holographic rate from Eq.~\eqref{eq:int_to_self}, evaluated at for $0.3\leq\alpha_4\leq 0.4$.}
        \label{fig:hlt_comp}
\end{figure}

Ref.~\cite{Bonanno:2026ocw} instead computes the topological rate on the light-cone, which, in our notation reads
\begin{equation}
    \Gamma_{\rm top}(k)=\left(\frac{\als}{2\pi}\right)^2\frac{2}{1-e^{-k/T}}\text{Im}\,G^{R}(k,k).
\end{equation}
Their approach necessarily does rely on analytical continuation from the related Euclidean correlator~\cite{Hansen:2019idp}. In Fig.~\ref{fig:hlt_comp}, we compare the results from~\cite{Bonanno:2026ocw}, which are continuum-extrapolated for pure-glue at $T=1.24\,T_c$, to those obtained using our rate from Eq.~\eqref{eq:int_to_self}.

\subsubsection*{Discussion}
Translating the coupling of $\mathcal{N}=4$ SYM, to the setups associated with the aforementioned lattice studies does not constitute a well-defined mapping. For the sake of getting a handle on the relative size of our results, we have nevertheless compared to those from~\cite{Neubauer:2026avh,Bonanno:2026ocw} for couplings in the range $\alpha_4=0.3 - 0.4$. This coincides approximately with the value of $\als$ typically used in heavy-ion collisions. For $\alpha_4=0.4$, our results are consistent with those from~\cite{Neubauer:2026avh}. They are however well below those from~\cite{Bonanno:2026ocw}, particularly for $k/T\gtrsim 2$, in which range they find a fit 
\begin{equation}
    \frac{1}{T^4}\Gamma_{\rm top}=c_0+c_1\left(\frac{k}{T}\right)^{\gamma},
\end{equation}
with $c_1=0.158(43)$ and $\gamma=1.20(11)$. For the Chern-Simons rate (at $k=0$), which is barely visible in Fig.~\ref{fig:hlt_comp}, our results lie beyond the error bars of the lattice data.

\section{Extrapolation to QCD}\label{sec:extrap}
We would like to understand the impact of strong-coupling effects on $\dNeff$, using the rate calculated in the previous section (see Eq.~\ref{eq:int_to_self}). One option would be to deform the holographic theory as a means to reproduce some of the features of QCD that are absent in $\mathcal{N}=4$ SYM. We will return to discuss this possibility in the Conclusion. In this work, we rather ``extrapolate'' our result from $\mathcal{N}=4$ to QCD, relying on an argument from~\cite{Liu:2006he}.

In heavy-ion collisions, a quark-gluon plasma (QGP) is created at temperatures of a few hundred $\text{MeV}$. Within this setting, there are many examples of quantities whose determinations from AdS/CFT are closer to the values inferred from experiment than those calculated from perturbative thermal QCD. This is particularly true for so-called ``dynamical quantities", such as production rates or transport coefficients. Examples include the ratio of shear viscosity to entropy density, $\eta/s$~\cite{Policastro:2001yc}, the heavy quark diffusion coefficient, $\kappa$~\cite{Casalderrey-Solana:2006fio}, as well as the transverse momentum broadening coefficient, $\hat{q}$~\cite{Liu:2006ug,Liu:2006he}. 

From the perturbative QCD side, even for temperatures above the electroweak crossover, the convergence of the perturbative expansions associated with these quantities is in general quite poor~\cite{Caron-Huot:2007rwy,CaronHuot:2008ni,CaronHuot:2008uw, Ghiglieri:2018dib}.\footnote{This is 
in contrast to ``thermodynamic quantities", whose perturbative determination we will touch on in Sec.~\ref{sec:results}.} Furthermore, pushing calculations beyond $\mathcal{O}(g_s)$ is in general extremely difficult\footnote{See~\cite{Liou:2013qya,Blaizot:2013vha,Ghiglieri:2022gyv} for studies on $\mathcal{O}(g_s^2)$ corrections to $\hat{q}$. In addition, as first pointed out in~\cite{CaronHuot:2008ni}, it is possible to capture contributions from the soft and ultrasoft modes for light-cone observables using a dimensionally reduced theory \cite{Braaten:1994na,Braaten:1995jr,Braaten:1995cm,Kajantie:1995dw,Kajantie:1997tt}. This has led to the non-perturbative determinations of these contributions for $\hat{q}$~\cite{Laine:2013lia,Panero:2013pla,Moore:2019lgw} and the asymptotic mass, $m_{\rm\infty}$~\cite{Moore:2020wvy,Ghiglieri:2021bom,Ghiglieri:2023ies}.}. See the discussion in App.~C of~\cite{Bouzoud:2024bom} and references therein for more details.

From the point of view of vacuum physics, $\mathcal{N}=4$ SYM and QCD are obviously very different. However, based on the observations alluded to above, it is not too far-fetched to model the QGP at few hundred MeV, or possibly higher, using strongly coupled $\mathcal{N}=4$ SYM matter as a starting point. Since both are strongly coupled quantum matter, as long as $T$ is not far from $\Lambda_{\rm QCD}$, there are no additional scales present in the problem. Hence, the fact that vacuum QCD breaks conformal symmetry, which, by contrast, is present in $\mathcal{N}=4$ SYM, may not affect the physics of transport in decisive ways. There is an important difference, however, in the number of degrees of freedom that each theory possesses. In turn, this affects how one should translate the coupling strength in one theory to another, as discussed by~\cite{Liu:2006he}.

Note that our result for the correlator that enters the rate, at the level of $G^R$, is independent of the coupling but depends on $N_c$. This is because of the way in which the scalar field $\tilde{\phi}$ that acts as a source for $\tfrac{1}{4} F\tilde{F}$ appears in the holographic calculation.\footnote{It is interesting to note that the operator $F\tilde{F}$ does not appear with a power of the coupling $\alpha_4$ in the holographic calculation, contrary to how it appears in the KSVZ Lagrangian~\eqref{eq:ksvz_eft}. The latter combination is natural from the point of view of renormalization, but the former is missing a factor of the coupling. This is not significant in our CFT setup because the coupling does not run, but it may be of interest in the construction of related observables in non-conformal holographic models.} Put differently, to relate $\tilde{\phi}$ with the axion $\phi$ normalized as in Eq.~\eqref{eq:ksvz_eft}, one needs to account for the additional prefactors in that expression. Only after combining the $F\tilde{F}$ correlator with the prefactors that couple it to the axion field in the way that the Peccei-Quinn mechanism describes we obtain a function of the 't Hooft coupling as $\lambda^2 \propto \alpha_4^2 N_c^2$. As such, we have to prescribe how this coupling should be reinterpreted if one wants to use our result as a QCD proxy. For practical purposes, because it seems to work well for $\hat{q}$~\cite{Liu:2006he}, we propose to use the same prescription to rescale the coupling in our strongly coupled case. This adds up to saying that we will map $\mathcal{N}=4$ quantities to QCD quantities by multiplying them by the ratio of entropy densities $s_{\rm QCD}/s_{\mathcal{N}=4}$ for each power of the coupling $\lambda$ that appears in the result.

\begin{figure}
    \centering
        \includegraphics[width=\linewidth]{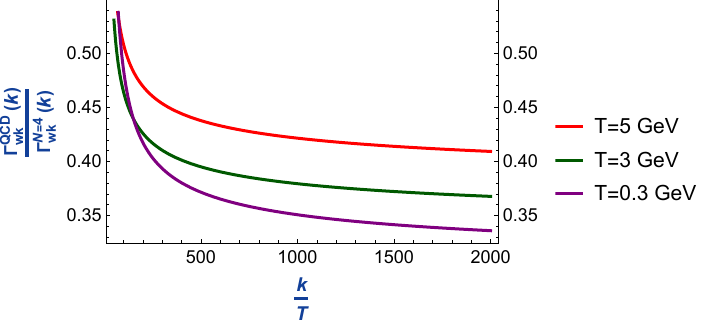}%
        \caption{Ratio of weakly coupled rates for a few different temperatures. As discussed in the main text, the ratios are not so far off the estimate coming from the conjecture of~\cite{Liu:2006he}.}
        \label{fig:qcd_vs_neq4_ratio}
\end{figure}

With this assumption in mind, in the end, we understand that we can estimate the strongly coupled QCD rate by multiplying the $\mathcal{N}=4$ one by the ratio
\begin{equation}
\nu\approx\bigg(\frac{s_{\text{QCD}}}{s_{\mathcal{N}=4}}\bigg)^2=\bigg(\frac{16+\frac{21}{2}N_{f}}{120}\bigg)^2\approx\begin{cases}
			0.16, & N_{\rm f}=3\\
            0.23, & N_{\rm f}=4\\
            0.33, &  N_{\rm f}=5
		 \end{cases},
\label{eq:est}
\end{equation}
for $\Nc=3$. We compare this prescription against the ratio between weak-coupling results. In Fig.~\ref{fig:qcd_vs_neq4_ratio}, for $k\gg T$, we compare the LO $\mathcal{N}=4$ rate, to the LO QCD rate, both of which are found in Eq.~\eqref{eq:wk_asym}. Reassuringly, the ratios there are not too far off those from Eq.~\eqref{eq:est}.\footnote{The reader may wonder why we have not used the $N_{\rm f}=0$ case of Eq.~\eqref{eq:est} in our comparison to lattice data in Sec.~\ref{subsec:latt}. The conversion factor is $\nu\approx 0.02$ in this case, which leads to a rate that misses the lattice data by orders of magnitude. We furthermore remark that the ratio between the LO rates for $N_{\rm f}=0$ is about $0.2$.} It is not surprising that the mismatch between the ratios is worse for lower temperatures, where higher-order corrections are larger. At the same time, even though the quantitative agreement is better at higher temperatures, at some point the assumption that the QGP is approximately conformal must cease to be a reasonable one. Note that the explanation for the larger $\mathcal{N}=4$ rate is completely transparent from perspective of the weak-coupling calculation. As demonstrated in App.~\ref{app:wk}, the extra scalars increase the magnitude of the $\mathcal{N}=4$ rate, both through the bosonic contribution of the hard piece, as well as an increase to the Debye mass~\cite{Ghiglieri:2018ltw}.

\section{Impact of strong-coupling on $\Delta N_{\text{eff}}$}\label{sec:results}

In this section, we use our QCD-extrapolated strongly coupled rate from Eqs.~\eqref{eq:int_to_self},~\eqref{eq:est} to compute the axion contribution to $\dNeff$. For the sake of practicality, we should first rewrite Eq.~\eqref{eq:boltz_start} in such a way that makes it easier to solve numerically. This is a standard exercise, which we first repeat here for the unfamiliar reader. Those purely interested in the results for $\dNeff$ are invited to skip ahead to Sec.~\ref{subsec:res}.

\subsection{Preparing the Boltzmann equation}
 
To start off, we put Eq.~\eqref{eq:boltz_start} in terms of 
\emph{comoving momentum}, which is defined according to
\begin{equation}
    k_t=k_{t_{\rm i}}\frac{a(t_{\rm i})}{a(t)},
    \label{eq:comov}
\end{equation}
 where $k_t$ is the redshifted momentum at some time, $t$, with respect to the momentum at an initial time, $t_{\rm i}$. $a(t)$ is the scale factor appearing in the FRLW metric~\cite{Baumann:2022mni},
 \begin{equation}
    ds^2=dt^2-a(t)^2 \delta^{ij}dx_idx_j.
 \end{equation}
 Writing 
 \begin{equation}
     \frac{df_\phi(k_t)}{dt}=\frac{\partial f_\phi(k_t)}{\partial k_t}\frac{\partial k_t}{\partial t}
    +\frac{\partial f_\phi(k_t)}{\partial t},
 \end{equation}
 and using the definition of the Hubble rate, $H(t)\equiv (da(t)/dt)a(t)$, along with  Eq.~\eqref{eq:comov}, one may eliminate the Hubble term from Eq.~\eqref{eq:boltz_start}, leaving the total derivative
 \begin{equation}
    \frac{d f_\phi(k_t)}{dt}\approx \Gamma(k_t)\Big[\nbe(k_t)-f_{\phi}(k_t)\Big],
    \label{eq:boltz_intermed}
 \end{equation}
where we have also dropped additional terms that are suppressed in the limit that $T\ll \fpq$. 

Given the form of our result for the interaction rate from Sec.~\ref{sec:sc}, it will moreover be convenient to solve the Boltzmann equation with temperature as the evolution variable. In an adiabatically expanding universe, the entropy in a comoving volume $s a^3$, is conserved. Differentiating then with respect to time provides the useful relation $ds/dt=-3Hs$, which, when combined with the thermodynamic identity $ds/dT=s/(c_s^2T)$ yields
\begin{equation}
    \frac{dT}{dt}=-3c_s^2HT,
\end{equation}
with $c_s$ the speed of sound. Inserting this into Eq.~\eqref{eq:boltz_intermed} finally produces
\begin{equation}
    \frac{df_{\phi}(k_T)}{dx}\approx\frac{\Gamma\left(k_T\right)}
    {3H(T)c_s^2(T)}\Big[\nbe\left(k_T\right)
    -f_{\phi}\left(k_T\right)\Big],
    \label{eq:boltz_fin}
\end{equation}
 where we have introduced the dimensionless evolution variable $x\equiv\ln T_{\rm i}/T$, and 
 \begin{equation}
    \frac{k_{T}}{T}=\frac{k_{T_{\rm i}}}{T_{\rm i}}\left(\frac{s(T)/T^3}{s(T_{\rm i})/T_{\rm i}^3}\right).
 \end{equation}
 We furthermore remark that, through a Friedmann equation, the Hubble rate is related to the energy density, $e$, (see Eq.~\eqref{eq:ed_def}) via
 \begin{equation}
     H(T)=\sqrt{\frac{8\pi e(T)}{3m_{\rm P}^2}},
 \end{equation}
with $m_{\rm P}=1.2209\times10^{19}\,\text{GeV}$, the Planck mass. 

\subsection{Results}\label{subsec:res}

Now we are ready to solve Eq.~\eqref{eq:boltz_fin} and compute $\dNeff$ from its solution. The system, comprised of axions plus all SM particles should be initialized at some temperature, $T_{\rm i}$, such that $\Gamma(k_{T_{\rm i}})\gg H(T_{\rm i})$ for all of the axion modes.\footnote{In reality, it may be that some of low-momentum modes have already frozen out at this temperature. As we explain in what follows, assuming the reheating temperature was sufficiently larger than our $T_{\rm i}$, so that all of the axion modes could have equilibrated earlier on and then frozen out when the number of thermal degrees of freedom was effectively constant, this should not affect the axion contribution to $\dNeff$. We have explicitly checked this.} This temperature, which we call $T_{\rm i}=2000\,\text{GeV}$, must at the same 
time be far below $\fpq$, so that further irrelevant operators in the effective description of Eq.~\eqref{eq:ksvz_eft} can be reliably neglected. As the universe expands and cools, eventually the interparticle distance will be large enough to render axion production inefficient, causing the axions to freeze out; the evolution of Eq.~\eqref{eq:boltz_fin} should be cut when $\Gamma(k_T)\ll H(T)$ for all of the axion modes.

The studies~\cite{Bouzoud:2024bom,Bouzoud:2026rur} indicate
that while most of the modes freeze out at temperatures 
above $\mathcal{O}(10)\,\text{GeV}$, out-of-equilibrium production, sourced by the growth of the QCD coupling closer to the QCD crossover drives some of the modes back towards equilibrium. It is nevertheless not clear to what extent the results of~\cite{Bouzoud:2024bom,Bouzoud:2026rur} can be trusted in this regime, where $g_s\gtrsim 1$. Indeed, this finding serves as a major source of motivation for the calculation that we have carried out here. 

We cut the evolution of our solver at $T_{\rm f} = 200\,\text{MeV}$, purely 
because our holographic description is not capable 
of describing dynamics at and below the crossover. It should nevertheless be possible 
to improve on this aspect of our approach, and we come back 
to discuss this in the Conclusion. We mention that thermal axion production has been studied 
across the QCD transition from matching the perturbative QCD rate with that of Chiral Perturbation Theory (ChPT)~\cite{DEramo:2021psx,DEramo:2021lgb}, whereas~\cite{Bianchini:2023ubu,Notari:2022ffe} have determined the rate in this region from a phenomenological fit to pion scattering data.

Moving ahead, Eq.~\eqref{eq:boltz_fin} is solved separately for a range of modes, and the corresponding set of solutions is then integrated according to 
\begin{equation}
    e_\phi=g_\phi\int\frac{d^3\mathbf{k}}{(2\pi)^3}kf_{\phi}(k),
    \label{eq:ed_def}
\end{equation}
to calculate the axion's energy density, with $g_\phi=1$ for a scalar. We neglect the contribution of the axion's energy density in the solution of Eq.~\eqref{eq:boltz_fin}, which amounts to a percent-level error at temperatures above the QCD crossover~\cite{Bouzoud:2024bom}. Since our description does not attempt to model the regime below $T_{\rm f}=200\,\text{MeV}$, we take the axions to free-stream thereafter until the time of CMB decoupling at $T_{\rm CMB}\approx 0.3\, \text{eV}$. From entropy conservation, this yields
\begin{equation}
    \dNeff=\frac{8}{7}\left(\frac{11}{4}\right)^{4/3}\frac{s^{4/3}(T_{\rm CMB})}{s^{4/3}(T_{\rm f})}\frac{e_{\phi}(T_{\rm f})}{e_{\gamma}(T_{\rm CMB})},
    \label{eq:dneff_final}
\end{equation}
where $s(T)=2\pi^2 g_{*\rm {S}}(T)T^3/45$, and $g_{*\rm {S}}(T)$ is the effective entropy number of degrees of freedom in the SM.

For the thermodynamic quantities entering Eqs.~\eqref{eq:boltz_fin} and ~\eqref{eq:dneff_final}, we employ the results from~\cite{Laine:2006cp,Laine:2015kra}, which are obtained from weakly coupled computations at temperatures down to a few hundred $\text{MeV}$, where a matching to 4D lattice results is performed. While it would be desirable to relax the weak-coupling approximation across our entire calculation, this is not currently practical, given the high temperature at which we need to initiate the solver for Eq.~\eqref{eq:boltz_fin}. In any case, it is reasonable to expect that weak-coupling determinations of these quantities would give rise to a relatively insignificant error to $\dNeff$, since their corrections start at $\mathcal{O}(g_s^2)$, unlike dynamical rates, such as $\Gamma(k)$, for instance. Furthermore, perturbative corrections have been in general calculated to much higher orders in the coupling\footnote{For an extended discussion on this point, we again refer the reader to App. C of~\cite{Bouzoud:2024bom}. See~\cite{Ghiglieri:2020dpq} for a recent review on perturbative thermal field theory.}. Though not included in~\cite{Laine:2015kra}, the final piece of the $\mathcal{O}(g_s^6)$ correction to the QCD pressure has recently obtained~\cite{Kajantie:2026hgd,Chala:2026net}, in what represents a landmark achievement. We mention that there has recently been progress in computing the QCD equation of state with 4D lattice simulations up to temperatures above the electroweak crossover~\cite{Bresciani:2025mcu}. Despite the discussion above, it would be interesting to understand their impact on freeze-out calculations, such as the one we are performing here, once these simulations become practically competitive with respect to high-temperature EFT approaches such as~\cite{Laine:2015kra}. For what concerns the factors of the running coupling appearing in Eq.~\eqref{eq:int_to_self} -- evaluated at $\mu = 2\pi T$ --  we use the determination from~\cite{Laine:2019uua}, which is accurate up to five loops, and accounts for quark mass thresholds~\cite{running}. 

\begin{figure}
    \centering
        \includegraphics[width=0.8\linewidth]{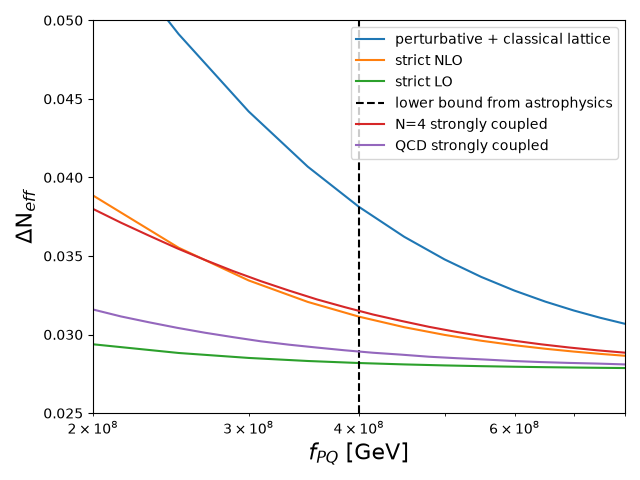}%
        \caption{Comparison of the axion contribution to $\dNeff$ from a variety of weak- and strong-coupling interaction rates. The holographic 
        $\mathcal{N}=4$ SYM and (extrapolated) QCD results are shown in red and purple respectively. The others represent various weak-coupling determinations, and correspond to the data shown in Fig $9$ (right) in~\cite{Bouzoud:2026rur}.}
        \label{fig:dNeff_comp}
\end{figure}
In Fig.~\ref{fig:dNeff_comp} we plot the axion contribution to $\dNeff$ for a range of values of $\fpq$, as computed from the strongly coupled rates of Eq.~\eqref{eq:int_to_self} and Eq.~\eqref{eq:est}. The $\fpq$-range is centered around the bound $\fpq\gtrsim 4\times10^8\,\text{GeV}$, which originates from a calculation of neutrino emissivity off the supernova, SN1987A~\cite{Carenza:2019pxu}. We have also shown some data from~\cite{Bouzoud:2026rur}. To further elaborate, the strict LO curve corresponds to solving Eq.~\eqref{eq:boltz_fin} with the QCD rate only valid for $k\gtrsim T$. For smaller values of momenta, this rate goes negative, and is set to zero in the Boltzmann solver. The strict NLO curve, first computed in~\cite{Bouzoud:2024bom}, includes $\mathcal{O}(g_s)$ corrections, and is valid in the same momentum range. The $\mathcal{O}(g_s)$ corrections are momentum-independent, though numerically sizable, leading to a large boost with respect to the LO result, visible in Fig.~\ref{fig:dNeff_comp}.

\begin{figure}
    \centering
        \includegraphics[width=0.8\linewidth]{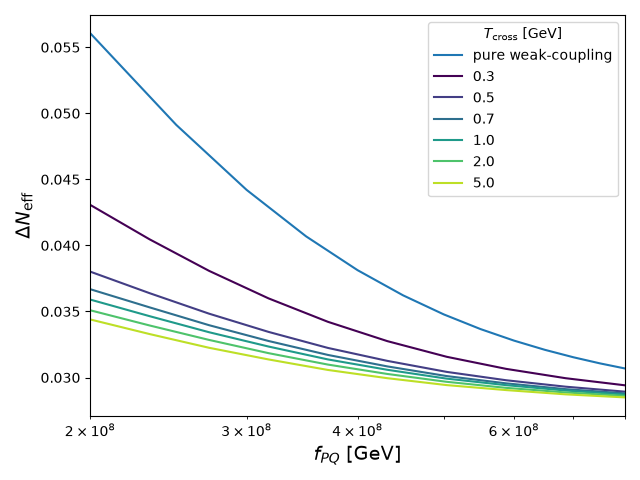}%
        \caption{Axion contribution to $\dNeff$ from interaction rate that switches weak-coupling determination to the strong-coupling one at some temperature $T_{\rm cross}$.}
        \label{fig:dNeff_switch}
\end{figure}

The perturbative $+$ classical lattice curve represents the most advanced weak-coupling treatment of $\Gamma(k)$ to date~\cite{Bouzoud:2026rur}. In more detail, it fuses an LO computation for $T\gg k\gg g_s^2T$ with the NLO determination described above, together with results from classical lattice simulations~\cite{Moore:2010jd,Laine:2022ytc}, and input from a 4D lattice calculation of the sphaleron rate~\cite{BarrosoMancha:2022mbj}. It should be noted, however, that the lattice results from~\cite{Laine:2022ytc}, are at zero spatial momentum, and are \emph{extrapolated} to the light-cone in~\cite{Bouzoud:2026rur}. Indeed, they are defined up to a ``fudge factor'', $\phi_{\rm M}$, which we have fixed to $1$ in Figs.~\ref{fig:dNeff_comp} and~\ref{fig:dNeff_switch} for the sake of comparison. Even for the smallest value of $\phi_{\rm M}$ they consider, their $\dNeff$ prediction is still much larger than the strict NLO one, and hence larger than the ones coming from holographic rates.

The fact that the $\dNeff$ contribution from the strongly coupled rates lies above that of the LO QCD rate follows directly from the results of the previous sections. Be that as it may, this comparison is not physical in the sense that we have initiated the Boltzmann temperature at a temperature where the plasma is certainly not strongly coupled. For this reason, we have also studied the situation where the system is initiated at $T_{\rm i}$, evolving according to the weakly coupled rate, $\Gamma_{\rm{pt}+\rm{cl}}$ from~\cite{Bouzoud:2026rur}. We then switch on the strongly coupled QCD rate from Eq.~\eqref{eq:est} instantaneously according to 
\begin{equation}
    \Gamma(k)=\Theta(T-T_{\rm cross})\Gamma_{\rm{pt}+\rm{cl}}(k)+\Theta(T_{\rm cross}-T)\Gamma_{\rm{str}}(k).
    \label{eq:switch}
\end{equation}
While also clearly unphysical, this prescription allows us to implement the weak- and strong-coupling rates in their expected regimes of validity, thereby providing a qualitative handle on how strong-coupling effects affect the extraction of $\dNeff$. In Fig.~\ref{fig:dNeff_switch}, we look at the $\dNeff$ contribution for a set of values of $T_{\rm cross}$. The top blue curve represents the case where no switching is performed; it is the same data as the perturbative $+$ classical curve in Fig.~\ref{fig:dNeff_comp}. The largest value of $T_{\rm cross}$ that we consider, equal to $5\,\text{GeV}$, predicts a $\dNeff$ contribution that lies well below the prediction from the strict NLO rate, shown in Fig.~\ref{fig:dNeff_comp}. 

For values of $\fpq$ around the aforementioned lower bound, the later one switches to $\Gamma_{\rm{str}}(k)$, the larger the contribution to $\dNeff$. Even so, the spacing between $T_{\rm{cross}}$ clearly does not translate to a linear boost in $\dNeff$. Instead, there is a significant sensitivity to the temperature at which the strongly coupled rate is switched on. To understand why, note that $\dNeff\sim (1/g_{*\rm {S}}(T_{\rm dec}))^{4/3}$, from Eq.~\eqref{eq:dneff_final}, where $T_{\rm{dec}}$ is an instantaneous decoupling temperature.\footnote{In our approach, we allow for the possibility that the axions do not decouple instantaneously. See~\cite{Bouzoud:2024bom} for a study on the induced uncertainty to $\dNeff$ from this approximation.} First, consider the situation where $\fpq\gtrsim 10^9\,\text{GeV}$, meaning that all of the modes freeze-out above the electroweak crossover. Since $g_{*\rm {S}}(T)$ is approximately constant in this regime, $\dNeff$ is essentially temperature-independent, and the $\dNeff$ prediction is practically independent of the interaction rate one uses, as suggested by Fig.~\ref{fig:dNeff_comp}.\footnote{This is more clearly observable in Fig.~$8$ from~\cite{Bouzoud:2024bom}, where a larger range of $\fpq$ is shown.} In fact, all $\dNeff$ curves approach what would be obtained with the free-streaming solution to Eq.~\eqref{eq:boltz_fin}. Now, let us return our attention to smaller values of $\fpq$. In this scenario, some of the modes can freeze out closer to the QCD crossover, where the number of thermal degrees of freedom of the SM drops drastically. A small change in $g_{*\rm {S}}(T_{\rm dec})$ -- resulting from a different choice of rate in that regime -- can therefore lead to a very large difference in $\dNeff$. The point we are making here on the sensitivity of $\dNeff$ to $\Gamma(k)$ in this regime is of course well-known. We however wish to emphasize that to say something more precise with respect to how a holographic treatment of the strong-coupling regime affects $\dNeff$, a more careful matching of the perturbative and holographic rates will be necessary. We aim to return to address this challenge in the near future.

\section{Conclusion and outlook}\label{sec:conc}
In this exploratory study, we have used holography to study the thermal production of an axion from a strongly coupled plasma. Our main result is Eq.~\eqref{eq:int_to_self}, the interaction rate for an axion coupled to an $\mathcal{N}=4$ SYM plasma, and it is extremely well approximated by the analytical formula, Eq.~\eqref{eq:str_fit_fin},
\begin{align}
    \Gamma_{\rm fit}(k) = \frac{\alpha_4^2 N_c^2 T^3 }{32 \pi f_{\rm PQ}^2 } \left( 1 + \left(  \frac{a^3 k}{2\pi T} \right)^{12/5} \right)^{\frac{5}{36}} \, , & & a = 1.187945 \, .
\end{align}
This expression is remarkable, in the sense that it is (albeit weakly) power-law enhanced in $k$, as opposed to the LO weak-coupling result, Eq.~\eqref{eq:neq4_weak_rate}, which is rather logarithmically enhanced. For the range of couplings relevant around and above the QCD crossover, the strong-coupling result is larger by about a factor of $2$, though this is rather due the numerical prefactor, as opposed to the $k-$dependent piece. 

Comparing to recent pure-glue lattice results~\cite{Neubauer:2026avh,Bonanno:2026ocw}, we see rough agreement for the case of the first reference, whereas our rate undershoots the lattice data for the second one. In the future, rather than serving to validate our results, we envisage leveraging such lattice investigations -- improved to incorporate dynamical quarks for a range temperatures -- to instead constrain a more realistic holographic model, which attempt to model some of the salient features of QCD, which are absent in our current setup. We return to this point below.

In Sec.~\ref{sec:extrap}, we have extrapolated our strongly coupled $\mathcal{N}=4$ rate to QCD, using the conjecture from~\cite{Liu:2006he}, which amounts to multiplying the former by $\nu$, given in Eq.~\eqref{eq:est}. In comparing to the ratio of (LO) weak-coupling rates between the two theories, we see decent agreement between the regimes of different coupling strengths. We then use this extrapolated rate to compute the axion contribution to $\dNeff$ in Sec.~\ref{sec:results}. We have demonstrated in Fig.~\ref{fig:dNeff_switch} that the reduction in $\dNeff$ from strong-coupling effects -- with respect to what is obtained with the state-of-the-art perturbative rate~\cite{Bouzoud:2026bgn} -- is significant, and is furthermore very sensitive to the temperature at which the rates are switched. 

For what concerns $\dNeff$, we emphasize that our prescription from Eq.~\eqref{eq:switch} is not physical, but rather intended to get a first handle on the impact of strong-coupling. It would be desirable to arrive at a more satisfactory prescription by matching the different rates across a smooth transition. This of course presumes that the temperature-window in which neither rate is applicable is not too large, and it is not yet clear to what extent this is true.

While we expect key features of our strongly coupled rate to be qualitatively robust, it would be certainly be desirable to repeat the analysis with more general holographic backgrounds that introduce additional scales in the problem. The simplest generalization to our setup would be to modify the black brane metric~\eqref{eq:metric} in a well-motivated way, either by considering phenomenologically motivated holographic theories that fit other QCD properties rather well~\cite{Karch:2006pv,Erlich:2005qh,Gursoy:2007cb,Gursoy:2007er,Gursoy:2009jd,Gursoy:2009kk,Arefeva:2018hyo,Rougemont:2023gfz,Hippert:2023bel,Khan:2026uqc}, or more theoretically-minded constructions such as Gauss-Bonnet deformations~\cite{Nojiri:1999mh,Buchel:2009sk,Myers:2010jv,Buchel:2018ttd,Grozdanov:2016vgg}. Our present calculation constitutes a necessary first step, but in order to account for QCD features via holographic modeling, such as a reliable quantitative treatment of the QCD crossover, one or multiple of the above directions may have to be pursued. We see these as logical next steps to follow this calculation.

\acknowledgments

We would like to thank Dietrich B\"odeker, J\'er\^ome Vandecasteele, Rasmus Nielsen, and Adam Pieczynski for insightful discussions. We are particularly indebted to Jacopo Ghiglieri for valuable discussions and comments. In addition, we are grateful to him reading through an early draft of this work, and for supplying metadata from~\cite{Bouzoud:2026bgn}, which we used in Fig.~\ref{fig:dNeff_comp} and Fig.~\ref{fig:dNeff_switch}. J.~K and E.~W acknowledge support from the Deutsche Forschungsgemeinschaft (DFG, German Research Foundation) through the CRC-TR $211$ `Strong-interaction matter under extreme conditions' -- project number $315477589$ -- TRR $211$.
B.~S. is supported in part by National Science Foundation grant PHY-2309135 to the Kavli Institute for Theoretical Physics (KITP) and by grant 994312 from the Simons Foundation. This research has benefited from the Mitchel Postdoctoral Scholar Career Development Fund at KITP.

 \appendix 
 \section{Weakly coupled rate}
 \label{app:wk}
In this Appendix we outline the calculation of the weakly coupled thermal interaction rate for hard axions, $\gammaw(k)$, from an $\mathcal{N}=4$ plasma. The calculation is very similar to its QCD counterpart, primarily because the $\mathcal{N}=4$ Yukawa terms are not relevant. We therefore point the reader towards~\cite{Graf:2010tv,Salvio:2013iaa,Bouzoud:2024bom} for further details.

It is convenient to split up the rate into two pieces
\begin{equation}
    \gammaw(k)=\gammaw^{\mathrm{h}}(k)+\gammaw^{\mathrm{s}}(k).
    \label{eq:wr_div}
\end{equation}
The hard part of the rate, $\gammaw^{\mathrm{h}}(k)$, is obtained from the usual expression from kinetic theory
\begin{equation}
    \gammaw(k)=\frac{1}{4k}\int d\Omega_{2\to 2}\sum_{1,2,3\in\text{SM}}|\mathcal{M}_{1+2\to 3+\phi}|^2\frac{f_1(p_1)f_2(p_2)[1\pm f_3(k_1)]}{\nbe(k)}
\end{equation}

The equilibrium phase space distributions are $f_{i}(p)=\nbe(p)$ for bosons and $f_{i}(p)=\nfd(p)$ for fermions. $P_1,\,P_2,\,P_3,\,K$ are the momenta of the two incoming particles, $1,2$ and of the outgoing $3$ and $\phi$ respectively. The relevant contributions are given by
\begin{align}
    &\gammaw^{\text{h}}(k)=\frac{g_4^6(\Nc^2 -1)}{128\pi^4\fpq^2k}\int d\Omega_{2\to2}
    \bigg\{T_{\rm{Ad}}\Big[\frac{su}{t}+\frac{st}{u}+\frac{tu}{s}\Big]\nbe(p_1)\nbe(p_2)\frac{[1+\nbe(k_1)]}{\nbe(k)}\nonumber
    \\&-\nf T_{\alpha}\frac{s^2+u^2}{t^2}\nfd(p_1)\nbe(p_2)\frac{[1-\nfd(k_1)]}{\nbe(k)}+\frac{\nf T_{\alpha}}{2}\frac{t^2+u^2}{s^2}\nfd(p_1)\nfd(p_2)\frac{[1+\nbe(k_1)]}{\nbe(k)}\nonumber
    \\&+\frac{\ns T_{i}}{2}\Big[\frac{su}{t}+\frac{st}{u}+\frac{tu}{s}\Big]\nbe(p_1)\nbe(p_2)\frac{[1+\nbe(k_1)]}{\nbe(k)}\bigg\},
    \label{eq:neq4_w_start}
\end{align}
with the $T_{\rm Ad}=\Nc,\,T_i,\,T_\alpha$ denoting the Dynkin indices, and $\nf,\,\ns$ the number of Weyl fermions and scalars respectively. The first line above corresponds to scatterings of the axion and only gauge bosons, the second line represents those including the fermions, and the third represents those including the scalars. In $\mathcal{N}=4$ SYM, all the matter fields transform under the adjoint representation, which implies $T_i=T_\alpha=\Nc$. Furthermore, $\nf=4$ and $\ns=6$.

As in QCD, this expression is IR-divergent, as can be seen from the $t-$ and $u-$channel contributions\footnote{The region giving rise to a divergence in the $s-$channel terms is suppressed in the phase space integration.}. The physical origin of this (logarithmic) divergence\footnote{See~\cite{Bouzoud:2024bom} for a detailed demonstration of how this logarithmic divergence arises.} is collective effects of the plasma, namely \emph{Landau damping}, emerging from the region where the exchanged gauge boson's momentum becomes spacelike and soft $\sim g_4T$. Cutting off this logarithm in the IR with the Debye mass (see Eq.~\eqref{eq:debye_masses}), as was done in~\cite{Masso:2002np}, gives the correct interaction rate, only to leading logarithmic accuracy. To get the LO-accurate rate, one should rather replace the vacuum propagator for the exchanged gauge boson with the Hard Thermal Loop (HTL)-resummed one~\cite{Braaten:1989mz,Braaten:1991gm}. This correct treatment, first deployed in the Abelian version of this setup~\cite{PhysRevLett.66.2183} dynamically screens the apparent divergence with a width for the spacelike soft gauge boson, as well as a screening mass.

Now we can understand the motivation behind the division in Eq.~\eqref{eq:wr_div}; the soft contribution is conveniently calculated directly from Eq.~\eqref{eq:retarded-a-self-energy}, whereas the hard piece is given by Eq.~\eqref{eq:neq4_w_start}. For the soft part, we can directly take the well-known result for the QCD case~\cite{Graf:2010tv,Bouzoud:2024bom}\footnote{This result can be analytically obtained using ``light-cone sum rules''~\cite{Aurenche:2002pd,CaronHuot:2008ni,Ghiglieri:2015zma}.},
\begin{equation}
   \gammaw^{\mathrm{s}}(k)=\frac{g_4^4(\Nc^2-1)T\mdfour^2}{2^{10}\pi^5\fpq^2}\ln\bigg(\frac{4k^2}{\mdfour^2}\bigg),
    \label{eq:htl_piece_aint}
\end{equation}
but with the LO $\mathcal{N}=4$ Debye mass, given below along with its QCD counterpart
\begin{equation}
    \mdfour^2=2g_4^2T^2\Nc\quad\quad,\quad\quad\md^2=\frac{g_{\rm s}^2T^2}{3}\Big(\Nc+\frac{N_{\rm f}}{2}\Big).
    \label{eq:debye_masses}
\end{equation}
To calculate~\eqref{eq:neq4_w_start}, it is convenient to parameterize the $t-$ and $u-$channel pieces differently from the $s-$channel ones
\begin{align}
    &\gammaw^{\rm h}(k)=\frac{g_4^6(\Nc^2 -1)}{2^{13}\pi^7\fpq^2k^2}\bigg\{\int_{-\infty}^{k}dq_0\int_{|q_0|}^{2k-q_0}dq\Big[\Nc I_{+++}^{t}(-1,0)
\nonumber
\\&+4\Nc I_{-+-}^{t}(1,0)+3\Nc I_{+++}^{t}(-1,0)-\frac{4\pi^2T^4k^2(q^2-q_0^2)}{q^4}(\Nc+2\Nc+3\Nc)\Big]\bigg\}\nonumber
\\&+\int_{k}^{\infty}dq_0\int_{|2k-q_0|}^{q_0}dq\Big[\Nc I_{+++}^{s}(-1,0)+2\Nc I_{--+}^{s}(2,0)+3\Nc I_{+++}^{s}(-1,0)\Big]\bigg\}.
\label{eq:neq4_weak_rate}
\end{align}
The functions $I_{abc}^{t},\,I_{abc}^{s}$, given in terms of polylogarithms and their definitions can be found in App. A of~\cite{Bouzoud:2024bom}. The second line comes from the need to subtract off the logarithmic divergence in ~\eqref{eq:neq4_w_start}. We have made explicit on this line, from left to right, the contributions from the gauge boson, fermion, and scalars respectively. We have checked our result using \autotherm~\cite{Bouzoud:2026bgn}, which is a modular code, capable of automating the determination of thermal interaction rates in cosmology.

It is worthwhile to compare this to the hard piece of the QCD LO result, which we take from Eq. $\text{A}.17$ of~\cite{Bouzoud:2024bom}
\begin{align}
    &\gammaw^{\rm h,\rm QCD}(k)=\frac{g_s^6(\Nc^2 -1)}{2^{13}\pi^7\fpq^2k^2}\bigg\{\int_{-\infty}^{k}dq_0\int_{|q_0|}^{2k-q_0}dq\Big[\Nc I_{+++}^{t}(-1,0)+4\Nc I_{-+-}^{t}(1,0)
\nonumber
\\&+3\Nc I_{+++}^{t}(-1,0)-\frac{4\pi^2T^4k^2(q^2-q_0^2)}{q^4}(\Nc+T_F N_f\Big]\bigg\}\nonumber
\\&+\int_{k}^{\infty}dq_0\int_{|2k-q_0|}^{q_0}dq\Big[\Nc I_{+++}^{s}(-1,0)+T_F N_f I_{--+}^{s}(2,0)\Big]\bigg\}.
\label{eq:qcd_weak_rate}
\end{align}
While the functional form of the two rates is quite similar, the $\mathcal{N}=4$ one is generically larger in magnitude due to the extra $\ns$ scalars, which are absent in QCD. To see this more clearly, we compare the LO weakly coupled rates for large momenta
\begin{equation}
    \gammaw(k)\overset{k\gg \pi T}{\approx}\frac{\left(\Nc^2-1\right)T}{(4\pi)^3\fpq^2}\begin{cases}
			\alfour^2\,\mdfour^2\Big[\ln\left(\frac{4}{\mdfour^2}\right)
            +\frac{7\zeta(3)}{\pi^2}\ln\left(\frac{k}{T}\right)-0.679847\Big], & \mathcal{N}=4\\
            \als^2\,\md^2 \Big[\ln\left(\frac{4}{\md^2}\right)
            +(2\Nc+3T_{\rm f}N_{\rm f})\frac{\zeta(3)}{\pi^2
            \left(\frac{\Nc}{3}+\frac{T_{\rm f}N_{\rm f}}{3}\right)}\ln\left(\frac{k}{T}\right)\nonumber
            \\-\frac{0.992309\,\Nc+0.054922\,
            T_{\rm f}N_{\rm f}}{\Nc+T_{\rm f}N_{\rm f}}\Big].& \text{QCD}
		 \end{cases}
    \label{eq:wk_asym}
\end{equation}
The QCD expression is taken from App. C of~\cite{Bouzoud:2026rur}, and the $\mathcal{N}$=4 one can be similarly obtained using methods from~\cite{Arnold:2008vd}.

\bibliographystyle{jhep.bst}
\bibliography{main.bib}

\end{document}